\documentclass[aps,prc,reprint,amsmath,amssymb,superscriptaddress,floatfix]{revtex4-2}

\usepackage{graphicx}
\usepackage{dcolumn}
\usepackage{bm}
\usepackage{tikz}
\usetikzlibrary{arrows.meta,positioning,calc,fit,backgrounds}
\usepackage[colorlinks=true,citecolor=blue,linkcolor=blue,urlcolor=blue]{hyperref}
\usepackage{orcidlink}

\begin{document}

\title{Neutron optical potentials from experimental scattering observables using radial basis function neural networks}

\author{Lucas A.~Souza\,\orcidlink{0000-0002-8711-956X}}
\email{lasouza@if.usp.br}
\affiliation{Independent Researcher, Minas Gerais, Brazil}

\date[]{}

\begin{abstract}
We investigate the reconstruction of the neutron–nucleus optical potential directly from experimental scattering observables using radial basis function neural networks (RBFNNs). For neutron scattering from $^{208}$Pb, the complex central and spin-orbit components of the optical potential are represented by Gaussian expansions without imposing the conventional Woods–Saxon geometry. Differential cross sections at 24 incident energies between 5.5 and 40 MeV, six analyzing-power data sets, and total cross sections are incorporated into a joint optimization, with neighboring potentials coupled through energy regularization. The radial Schrödinger equation is solved directly, and a discrete adjoint enables gradient-based optimization of the potential while elastic-channel contractivity is satisfied within numerical tolerance in the final fit. The reconstructed potentials reproduce the differential and total cross-section data more closely than the Koning–Delaroche global parametrization. Separate withheld-polarization tests within the regularized control models demonstrate information transfer between energies, reducing the mean analyzing-power prediction error by approximately 48\% relative to a cross-section-only reference. These results illustrate the potential of combining complementary scattering observables in data-driven optical-potential reconstruction.
\end{abstract}
\maketitle

\section{Introduction}

The optical model plays a central role in the theoretical description of nuclear scattering, accounting for both elastic scattering and the absorption of flux into nonelastic channels. Optical potentials are conventionally parametrized using Woods–Saxon volume and surface form factors. In nucleon–nucleus scattering, the highly successful global optical potential of Koning and Delaroche (KD2003)~\cite{Koning2003} is widely employed and serves as the reference throughout the present work.

Recent advances in machine learning, particularly in neural network methodologies, have opened avenues for addressing the optical-potential inverse problem. Several groups have exploited these tools to revisit scattering data accumulated over decades, advancing the construction and analysis of optical potentials.
Awasthi et al.~\cite{PINNInverse2026} employed a neural representation coupled to a differentiable variable-phase calculation to reconstruct the neutron--alpha interaction from scattering phase shifts. Souza and Otoniel~\cite{SouzaOtoniel2026} extended this approach to the narrow $D_{3/2}$ resonance in neutron--$^{16}$O scattering, also investigating the ambiguity of the reconstructed radial potential.
Balassa~\cite{Balassa2023} used an RBF representation for fixed-energy inversion from phase shifts.
Daningburg~\cite{Daningburg2026} fitted a neural potential to experimental cross sections, while a related approach learns corrections to a KD2003 baseline with uncertainty estimates~\cite{DaningburgFisher2026}.
Joint fits to several observables have also been developed within the dispersive optical model~\cite{DispersiveOM2024}, and Lei~\cite{Lei2026} investigated bidirectional emulation of optical-model calculations.
In the present approach, the scattering solver is retained explicitly and a discrete adjoint is used to optimize the potential directly against experimental observables.

Here, we explore the reconstruction of the neutron–nucleus optical potential directly from experimental scattering observables using radial basis function neural networks (RBFNNs). We consider neutron scattering from $^{208}$Pb, for which an extensive experimental database is available, including differential and total cross sections as well as analyzing powers. The central and complex spin-orbit components of the optical potential are represented by flexible Gaussian expansions, allowing their radial structure to be investigated beyond the conventional Woods–Saxon geometry. Potentials at 24 incident energies between 5.5 and 40 MeV are optimized jointly, with neighboring energies coupled through a smoothness penalty rather than a prescribed global functional dependence on energy.

A central aspect of this work is to investigate how complementary experimental observables and information from neighboring energies can be exploited in optical-potential reconstruction. In particular, we examine whether polarization measurements at a limited number of energies can improve the description of spin-dependent scattering observables at energies where such measurements are withheld. Together with the comparison against the established Koning–Delaroche global potential and the requirement of elastic-channel contractivity, these investigations provide a basis for assessing the potential of machine-learning techniques in the development of data-driven nuclear optical potentials.

\section{Scattering calculation}
\label{sec:theory} 
For neutron scattering from a spin-zero nucleus, as in the $n+{}^{208}$Pb system considered here, the local optical potential can be written as
\begin{equation}
 U_i(r)=V_i(r)+iW_i(r)+V_{{\rm SO},i}(r)\,\bm l\cdot\bm S,
 \label{eq:U}
\end{equation}
where $V_i$ and $W_i$ are the real and imaginary central terms, respectively, $V_{{\rm SO},i}$ is the complex spin-orbit form factor, and $i$ labels the incident laboratory energy. Angular momenta are in units of $\hbar$, and no Coulomb potential is present. The channel eigenvalues of $\bm l\cdot\bm S$ are $l/2$ and
$-(l+1)/2$ for $j=l\pm1/2$, respectively, so that $U_{lj}=V_i+iW_i+V_{{\rm SO},i}\times\{l/2,\,-(l+1)/2\}$. For each channel we solve
\begin{equation}
 u_{lj}''+\left[k^2-\frac{l(l+1)}{r^2}
             -\frac{2\mu}{\hbar^2}U_{lj}(r)\right]u_{lj}=0
 \label{eq:radial}
\end{equation}
by outward Numerov integration and free Riccati--Hankel matching.
We use nonrelativistic kinematics,
$E_{\rm cm}=E_{\rm lab}M/(M+m_n)$ and
$k=\sqrt{2\mu E_{\rm cm}}/\hbar$, where $m_n$ and $M$ are the neutron
and target masses and $\mu=m_nM/(m_n+M)$ is the reduced mass.
The neutron and target masses are 1.00866491588 and 207.976652005~u,
with $1~\mathrm{u}=931.49410242$~MeV/$c^2$ and
$\hbar c=197.3269804$~MeV~fm.
The radial wave functions satisfy the regularity condition $u_{lj}(r)\propto r^{l+1}$ as $r\to 0$.

To obtain the elastic $S$-matrix elements, the regular radial
wave functions are integrated outward and matched to the
asymptotic solutions. We use a radial mesh starting at
$10^{-4}$~fm with $\Delta r=0.02$~fm and extending to
$25.0001$~fm. The matching is performed at the
second-to-last mesh point ($24.9801$~fm), using a centered
three-point derivative. Both the numerical solution and
the asymptotic functions are evaluated at this radius.
The partial-wave cutoff is $l_{\max}=\lceil(35~\mathrm{fm})k\rceil$.
Real and complex arithmetic use float64 and complex128,
respectively.

To assess numerical accuracy, we vary the radial mesh spacing,
matching radius, and partial-wave cutoff, and compare the
results obtained with KD2003 using our Numerov solver
against an independently implemented DOP853 calculation.
At 5.5, 13.9, 24, and 40~MeV, this comparison yields
pooled logarithmic cross-section differences below
$1.7\times10^{-3}$ and maximum absolute analyzing-power
differences below $5\times10^{-3}$.

Here $S_l^+\equiv S_{l,j=l+1/2}$ and $S_l^-\equiv S_{l,j=l-1/2}$ are the
elastic $S$-matrix elements obtained from the asymptotic matching of
Eq.~\eqref{eq:radial}, and the amplitudes are defined by
\begin{align}
 A(\theta)&=\frac{1}{2ik}\sum_l[(l+1)(S_l^+-1)+l(S_l^--1)]P_l(\cos\theta),\\
 B(\theta)&=\frac{1}{2ik}\sum_l(S_l^+-S_l^-)P_l^1(\cos\theta),
\end{align}
with the Condon--Shortley convention for $P_l^1$. Thus
\begin{equation}
 \frac{d\sigma}{d\Omega}=|A|^2+|B|^2,\qquad
 A_y=\frac{2\operatorname{Im}(A^*B)}{|A|^2+|B|^2}.
 \label{eq:obs}
\end{equation}
This sign convention takes the polarization axis along $\bm k_{\rm in}\times\bm k_{\rm out}$, the standard Madison-convention normal to the scattering plane, matching the EXFOR-reported $A_y$ data used here.
Differential cross sections are reported in mb/sr ($1~\mathrm{fm}^2=10$~mb), and all cross-section fits use absolute values.
 
The RBF architecture in Fig.~\ref{fig:rbf_architecture} has a single
layer of localized basis functions whose amplitudes, centers, and widths
are adjustable. We use
\begin{align}
 V_i(r)&=-\sum_{k=1}^{3}A_{ik}\exp[-((r-c_{ik})/w_{ik})^2],\label{eq:rbfV}\\
 W_i(r)&=-\sum_{k=1}^{3}B_{ik}\exp[-((r-d_{ik})/v_{ik})^2],\label{eq:rbfW}\\
 V_{{\rm SO},i}(r)&=\sum_{k=1}^{2}C_{ik}\exp[-((r-e_{ik})/u_{ik})^2]\nonumber\\
 &\quad+i\sum_{k=1}^{2}D_{ik}\exp[-((r-f_{ik})/x_{ik})^2].
 \label{eq:rbf}
\end{align}
Each of the 24 energy nodes has 30 adjustable parameters, giving 720 in total, with no parameters shared between energies. The energy penalty couples these nodes but does not itself define a potential between them. For the total-cross-section contribution, we use piecewise-linear interpolation of the evaluated potential curves between adjacent energy nodes. The scattering equation is then solved at each
measurement's actual energy. Its loss gradient is distributed to both
neighboring sets of energy-specific parameters through the interpolation
weights.

The representation does not impose a Woods--Saxon geometry, but it has
explicit structural restrictions: a finite number of Gaussians, minimum
widths, bounded centers and amplitudes, an attractive real central term, an absorptive imaginary central term, a
radial shape penalty, and energy regularization. The bounds in
Table~\ref{tab:ansatz} are imposed by a sigmoid transformation.
\begin{table}[bt]
\caption{Allowed ranges and fixed common initial values of the RBF parameters in
Eqs.~\eqref{eq:rbfV}--\eqref{eq:rbf}, identical for every one of the 24 training energies.
Each term has its own independent amplitude, center, and width per unit
(3 units for $V$ and $W$, 2 for each of $\mathrm{Re}\,V_{\rm SO}$ and
$\mathrm{Im}\,V_{\rm SO}$), for 30 free parameters per energy in total. The lower block gives the same initial amplitudes, centers, and widths used at every energy.}
\label{tab:ansatz}
\begin{ruledtabular}
\begin{tabular}{lccc}
Term & Amplitude (MeV) & Center (fm) & Width (fm) \\
\hline
$V(r)$                      & $[0,80]$  & $[0,10]$ & $[0.3,4]$ \\
$W(r)$                      & $[0,30]$  & $[0,10]$ & $[0.3,4]$ \\
$\mathrm{Re}\,V_{\rm SO}(r)$ & $[-5,5]$  & $[0,10]$ & $[0.3,4]$ \\
$\mathrm{Im}\,V_{\rm SO}(r)$ & $[-5,5]$  & $[0,10]$ & $[0.3,4]$ \\
\hline
\multicolumn{4}{c}{Fixed common initial values} \\
$V, k=1$ & 31.7 & 4.6 & 2.7 \\
$V, k=2$ & 9.7 & 6.3 & 1.5 \\
$V, k=3$ & 41.7 & 0.1 & 3.7 \\
$W, k=1$ & 1.0 & 5.5 & 2.1 \\
$W, k=2$ & 1.8 & 7.2 & 1.1 \\
$W, k=3$ & 5.1 & 7.6 & 1.0 \\
$\mathrm{Re}\,V_{\rm SO}, k=1$ & -0.9 & 7.0 & 1.3 \\
$\mathrm{Re}\,V_{\rm SO}, k=2$ & -1.1 & 5.8 & 0.9 \\
$\mathrm{Im}\,V_{\rm SO}, k=1$ & -0.4 & 7.3 & 0.8 \\
$\mathrm{Im}\,V_{\rm SO}, k=2$ & 0.1 & 7.4 & 1.0 \\
\end{tabular}
\end{ruledtabular}
\end{table}

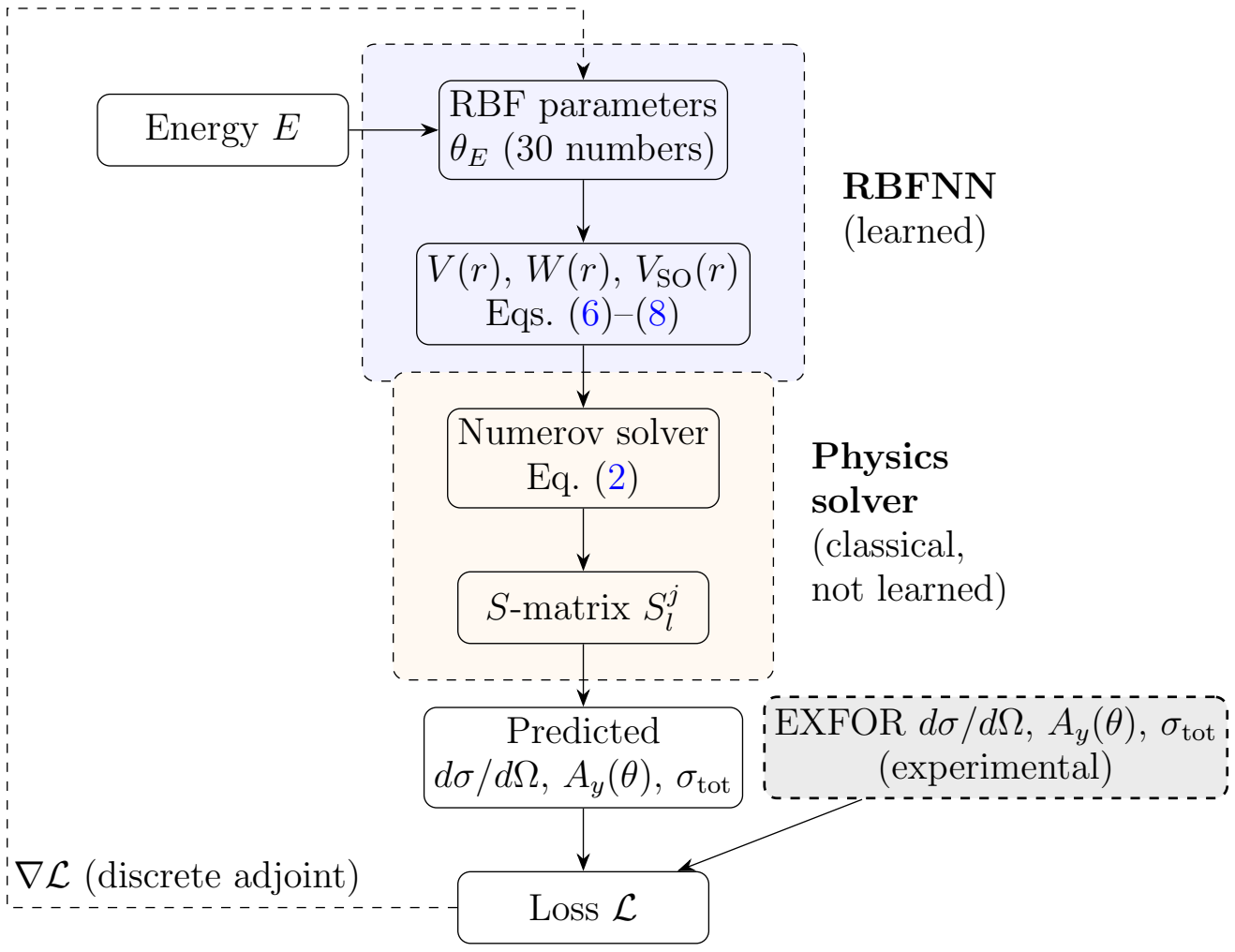
\begin{figure}[t]
  \vspace{3mm}
  \centering
  \resizebox{\columnwidth}{!}{%
  \begin{tikzpicture}[
      node distance=7mm and 10mm,
      box/.style={draw, rounded corners, align=center, minimum height=8mm,
                   minimum width=28mm, font=\large},
      data/.style={box, draw=black, thick, dashed, fill=black!8},
      >={Stealth[length=2mm]}
    ]
    \node[box] (E) {Energy $E$};
    \node[box, right=of E] (theta) {RBF parameters\\$\theta_E$ (30 numbers)};
    \node[box, below=of theta] (pot) {$V(r),\,W(r),\,V_{\rm SO}(r)$\\Eqs.~\eqref{eq:rbfV}--\eqref{eq:rbf}};
    \node[box, below=of pot] (solver) {Numerov solver\\Eq.~\eqref{eq:radial}};
    \node[box, below=of solver] (smat) {$S$-matrix $S_l^{j}$};
    \node[box, below=of smat] (pred) {Predicted\\$d\sigma/d\Omega,\,A_y(\theta),\,\sigma_{\rm tot}$};
    \node[box, below=of pred] (loss) {Loss $\mathcal{L}$};
    \node[data, above right=8mm and 6mm of loss] (data) {EXFOR $d\sigma/d\Omega,\,A_y(\theta),\,\sigma_{\rm tot}$\\(experimental)};

    \draw[->] (E) -- (theta);
    \draw[->] (theta) -- (pot);
    \draw[->] (pot) -- (solver);
    \draw[->] (solver) -- (smat);
    \draw[->] (smat) -- (pred);
    \draw[->] (pred) -- (loss);
    \draw[->] (data) -- (loss);
    \coordinate (gradabove) at ($(theta.north)+(0,8mm)$);
    \draw[->, dashed] (loss.west) -| ($(E.west)+(-10mm,0)$)
        node[pos=0.3, above, sloped, font=\large, align=center]
        {$\nabla\mathcal{L}$ (discrete adjoint)} |- (gradabove) -- (theta.north);

    \begin{pgfonlayer}{background}
      \node[draw, dashed, rounded corners, inner xsep=6mm, inner ysep=4mm,
            fill=blue!5, fit=(theta)(pot)] (nnfit) {};
      \node[draw, dashed, rounded corners, inner xsep=6mm, inner ysep=4mm,
            fill=orange!5, fit=(solver)(smat)] (solverfit) {};
    \end{pgfonlayer}
    \node[right=3mm of nnfit, font=\large, align=left, text width=24mm]
        {\textbf{RBFNN}\\(learned)};
    \node[right=3mm of solverfit, font=\large, align=left, text width=24mm]
        {\textbf{Physics solver}\\(classical, not learned)};
  \end{tikzpicture}%
  }
  \caption{Forward (solid arrows) and gradient (dashed arrow) flow at one
    training energy. The RBFNN (blue, detailed in
    Fig.~\ref{fig:rbf_architecture}) represents the optical potential,
    while the fixed Numerov solver (orange) integrates the radial
    Schr\"odinger equation. Gradients are computed through a discrete
    adjoint, checked by finite differences, and propagated back to the
    RBF parameters. Experimental data enter through the loss function
    (gray dashed box).}
  \label{fig:workflow}
\end{figure}

\begin{figure}[htb]
  \centering
  \includegraphics[width= \columnwidth]{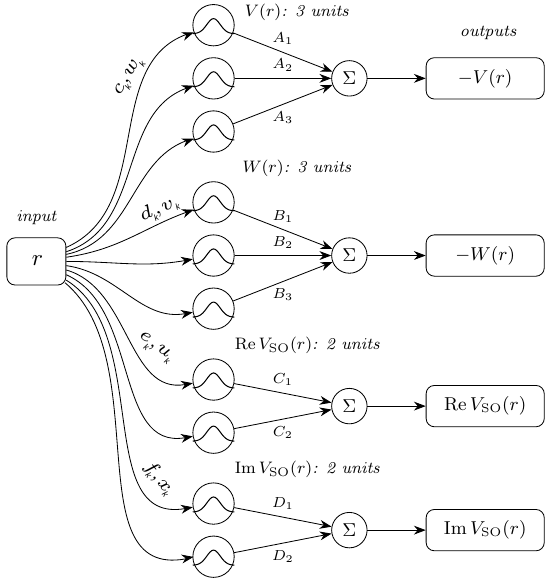}
  \caption{RBFNN architecture (the blue box of Fig.~\ref{fig:workflow}),
  Eqs.~\eqref{eq:rbfV}--\eqref{eq:rbf}: the single scalar input $r$ feeds 10 Gaussian
  kernels, split into 4 groups with no cross-connections, one group per
  potential term. Within each group, the kernels are summed with their
  own trained amplitude ($A_k$, $B_k$, $C_k$, or $D_k$) to give that
  term; each kernel's own center and width ($c_k,w_k$ for $V$;
  $d_k,v_k$ for $W$; $e_k,u_k$ for $\mathrm{Re}\,V_{\rm SO}$;
  $f_k,x_k$ for $\mathrm{Im}\,V_{\rm SO}$) are likewise trained.}
  \label{fig:rbf_architecture}
\end{figure}

\section{Objective, data, and validation design}
\label{sec:joint}
\subsection{Energy and radial regularization}
Here and below, $f_i(r)\equiv f(r;E_i)$ denotes any one of the potential
terms $V,W,V_{\rm SO}$ evaluated at
energy $E_i$, and $s$ is a term-specific energy scale fixed below. For
adjacent energies in sorted order define
\begin{equation}
 \operatorname{pen}(f_i,f_{i+1};s)
 =\Delta r\sum_{r\le15~\mathrm{fm}}
 \left|\frac{f_{i+1}(r)-f_i(r)}{s}\right|^2.
 \label{eq:penpair}
\end{equation}
For $N_E=24$ training energies, the similarity term is
\begin{equation}
 \operatorname{pen}_{\rm sim}=\frac{1}{N_E-1}\sum_{i=1}^{N_E-1}
 \frac{\sum_{f=V,W,V_{\rm SO}}\operatorname{pen}(f_i,f_{i+1};s_f)}{\Delta E_i},
 \label{eq:pensim}
\end{equation}
where $\Delta E_i=E_{i+1}-E_i$ and $(s_V,s_W,s_{\rm SO})=(50,20,5)$~MeV
are energy scales set by the typical magnitude of each term, so that
the penalty in Eq.~\eqref{eq:penpair} weighs each term relative to its
own size rather than in absolute MeV. The complex modulus includes both
spin-orbit components. Because the penalty scales as $1/s^2$, an equal
absolute change in $W$ is weighted $(s_V/s_W)^2=6.25$ times more
strongly than the same change in $V$. The parameter bounds also differ
between components.

Equation~\eqref{eq:pensim} is a first-order Tikhonov
penalty~\cite{Tikhonov1977} in energy.
If $\widetilde f(r,E)$ linearly interpolates the curves between adjacent
energies, then, with the same radial quadrature ($r\le15$~fm) and integration over the fitted energy interval,
\begin{equation}
 \int dE\,\Delta r\sum_r
 \left|\partial_E\frac{\widetilde f(r,E)}{s_f}\right|^2
 =\sum_i\frac{\operatorname{pen}(f_i,f_{i+1};s_f)}{\Delta E_i}.
\end{equation}
Thus the similarity term is proportional to the squared $H^1$ seminorm in energy, and the factor $1/\Delta E_i$ follows from integration over each interval. The pair penalty
has units fm and $\operatorname{pen}_{\rm sim}$ has units fm/MeV.
Accordingly $\lambda_{\rm sim}=5$~MeV/fm in the baseline objective.

A radial unimodality penalty restricts additional oscillations of the
central components. For $g_n=|f(r_n)|$, let $p$
be the index of its maximum for $r\le15$~fm and write
\begin{equation}
 \begin{aligned}
 Q[f]=\Delta r\bigg\{&\sum_{n<p}[\max(-\Delta g_n,0)]^2\\
                 &+\sum_{n\ge p}[\max(\Delta g_n,0)]^2\bigg\}.
 \end{aligned}
\end{equation}
This discourages decreases before the peak and increases after it, where
$\Delta g_n=g_{n+1}-g_n$. Its units are MeV$^2$~fm. Because $\Delta g_n$ is a finite difference rather than a derivative, the penalty depends on the radial mesh spacing; it is evaluated on the fixed training mesh. The per-energy objective contains
$\lambda_r(Q[V_i]+Q[W_i])$ with
$\lambda_r=5$~MeV$^{-2}$~fm$^{-1}$. This restriction is retained in
all matched controls. No additional monotonicity condition on absorption
as a function of energy is imposed.

\subsection{Data mismatch and optimization}

To quantify the agreement between calculated and experimental
differential cross sections, we employ a logarithmic residual,
which accounts for the large variations in cross-section
magnitude across the angular distribution. At each incident
energy, the experimental angular distribution is divided into
three regions defined by angular quantiles, with approximately
equal numbers of data points. The corresponding loss is
\begin{equation}
 L_{{\rm CS},i}=\frac13\sum_{b=1}^3
 \sqrt{\frac1{N_{ib}}\sum_{n\in b}
       [\ln(\sigma_{in}^{\rm calc}/\sigma_{in}^{\rm exp})]^2},
\end{equation}
where $N_{ib}$ is the number of experimental points in
angular region $b$ at energy $i$. This formulation assigns
equal weight to the three regions rather than computing
a single root-mean-square residual over the entire angular
distribution.
For reporting, we use the pooled logarithmic RMSE
$R_{\sigma,i}=\sqrt{N_i^{-1}\sum_n
[\ln(\sigma_{in}^{\rm calc}/\sigma_{in}^{\rm exp})]^2}$.
The reported mean averages $R_{\sigma,i}$ equally over the 24 energies,
while the analyzing-power mean averages the six polarization data sets equally. For included polarization sets,
$L_{Ay,i}=\sqrt{\langle(A_y^{\rm calc}-A_y^{\rm exp})^2\rangle}$.
The baseline objective for the matched controls is
\begin{align}
 \mathcal L&=\frac1{N_E}\sum_i\{L_{{\rm CS},i}
 +3I_i L_{Ay,i}+\lambda_r(Q[V_i]+Q[W_i])\}\nonumber\\
 &\quad+\lambda_{\rm sim}\operatorname{pen}_{\rm sim},
 \label{eq:loss}
\end{align}
where $I_i=1$ when the analyzing-power data at energy $i$ are included in training and $I_i=0$ otherwise. The corresponding loss term is omitted when $I_i=0$. The weight of 3 is a heuristic choice that increases the contribution of polarization data, which are available at fewer incident energies.
The total-cross-section contribution is given by
\begin{equation}
 L_{\sigma,{\rm tot}}=
 \sqrt{\frac{1}{N_t}\sum_{n=1}^{N_t}
 \left[
 \ln\frac{\sigma_{\rm tot}^{\rm calc}(E_n)}
          {\sigma_{{\rm tot},n}^{\rm exp}}
 \right]^2},
\end{equation}
where $N_t=40$ is the number of experimental measurements
from EXFOR 10944002, obtained using a 99\%-enriched
$^{208}$Pb target~\cite{Shamu1980}.
The complete objective function for the joint fit is then
\begin{equation}
 \mathcal L_{\rm joint} =
 \mathcal L
 + \lambda_{\sigma,{\rm tot}} L_{\sigma,{\rm tot}}
 + L_{\rm ctr},
 \label{eq:joint_loss}
\end{equation}
where $\lambda_{\sigma,{\rm tot}}=1$ and $L_{\rm ctr}$
is the contractivity penalty defined in
Eq.~\eqref{eq:contractivity}.
Since pointwise experimental uncertainties could not be digitized, the total-cross-section residuals are unweighted.

The optimization is performed using Adam in PyTorch,
with parameter bounds enforced through a sigmoid
reparametrization. A discrete adjoint of the Numerov recurrence and its asymptotic matching condition provides the scattering-loss gradient with respect to the radial potential arrays.
The gradients with respect to the Gaussian parameters
are then obtained analytically through the chain rule,
including the sigmoid transformation. The radial and
energy regularization terms are differentiated directly.
PyTorch handles the tensor operations and parameter
updates, while the scattering solver employs a custom
backward implementation.
Centered finite differences of the complete objective independently
check these derivatives, including the real parameters of both spin-orbit components,
angular-acceptance averaging, and the optional contractivity penalty.
The step-size audit spans $10^{-2}$ to $10^{-6}$ of each parameter range. Relative errors below $4\times10^{-6}$ were obtained in all seven validation cases, including the contractivity-penalty term and two alternative central-Gaussian counts.
A cosine learning-rate schedule then runs from 0.03 to 0.001 over 800
epochs, followed by 200 polishing epochs at 0.003 from the best
main-stage iterate, and the checkpoint is selected according to the training objective, without using held-out observations. All matched calculations use this fixed optimization budget; convergence to a global minimum is not assumed.

The matched controls and holdouts use a common data-independent Gaussian initialization, archived with the scripts. The similarity penalty and its gradient vanish initially because the potential curves coincide at all energy nodes.

\subsection{Controls and withheld data}
\label{sec:controls}
The four matched models are A (cross sections, no energy coupling), B
(cross sections and $A_y$, no energy coupling), C (cross sections with
energy coupling), and D (both observables with energy coupling).
All have the same radial basis, bounds, initializer, radial penalty,
and optimization budget. For A and B, $\lambda_{\rm sim}=0$; for C and D, the baseline similarity weight is used. Their contrasts assess the effects of polarization and energy coupling within the chosen parametrization.
In six additional calculations, we retain the energy coupling and differential cross sections at all 24 energies while withholding the entire analyzing-power data set at one of the six polarization energies in turn. Model C, which uses no polarization data, provides the matched reference.

Sensitivity calculations vary initialization, the similarity weight, the number of central Gaussian units, and data selection; they also examine the effect of the contractivity penalty. Relative to the matched D control (mean $R_\sigma=0.138$, mean $R_{Ay}=0.075$), one of two alternative seeds, both central-Gaussian counts, both similarity weights, the data-selection variant, and the contractivity-penalty variant give mean $R_\sigma$ between 0.124 and 0.175 and mean $R_{Ay}$ between 0.065 and 0.083. The remaining seed instead yields a markedly worse, non-contractive solution (mean $R_\sigma=0.437$, mean $R_{Ay}=0.327$, $\max|S_{lj}|=1.51$), indicating that outcomes can depend on initialization even within this fixed optimization budget.

\subsection{Elastic-channel contractivity}
The final joint fit differs from the matched controls in that it includes total-cross-section data and explicitly constrains elastic-channel flux. To discourage $|S_{i,lj}|>1$, we add the penalty
\begin{equation}
 L_{\rm ctr}=\frac{\lambda_{\rm ctr}}{N_E}
 \sum_{i,lj}\max\{ |S_{i,lj}|^2-1-2\epsilon,0\},
 \label{eq:contractivity}
\end{equation}
where the nonexistent $l=0,j=-1/2$ channel is omitted and the sum over
$i$ runs over the $N_E=24$ fitted energy nodes only: this is the sole
contractivity term entering the trained gradient. The final fit uses
$\lambda_{\rm ctr}=1000$ and $\epsilon=10^{-8}$, with only checkpoints
satisfying $\max_{i,lj}|S_{i,lj}|\le1+10^{-6}$ eligible for selection.
At the 40 total-cross-section measurement energies, where the potential
is instead evaluated by interpolation (Sec.~\ref{sec:theory}), the same
tolerance is checked post hoc as a further condition on checkpoint
eligibility, and contributes no gradient term of its own.

The final fit is initialized with the fixed 30-parameter vector in the lower block of Table~\ref{tab:ansatz}, repeated at all 24 energies. No fitted energy-specific parameters or optimizer state are loaded.

The same optimization schedule applies, and the chosen checkpoint
minimizes the combined training objective among iterates satisfying
the stated contractivity tolerance at both the 24 energy nodes and the
40 total-cross-section measurement energies. Checks use $\Delta r=0.02$,
0.01, and 0.005~fm, ten additional partial waves, and a 30-fm outer
grid. Across these 320 checks at 64 distinct energies, the maximum
change in total cross section is $9.1\times10^{-6}$~b. No final parameter rescaling is applied. The matched controls and holdouts omit both total-cross-section data and the contractivity penalty. Checked post hoc against the same tolerance, the six leave-one-$A_y$-out holdout models reach $\max|S_{lj}|$ between 1.09 and 1.11, with one to three of the 24 energies exceeding it, and the matched C control exceeds it at one energy ($\max|S_{lj}|=1.10$); these calculations are therefore not elastic-channel contractive, unlike the final constrained fit.

\subsection{Experimental data}
The baseline has 24 cross-section energies spanning 5.5--40~MeV. All cross-section data sets are drawn from
Refs.~\cite{Shamu1980,Kinney1974,Annand1985,Rapaport1978,
Dupuis2019,Roberts1991,Delaroche1983,Floyd1981,Hansen1985,
Finlay1984,DeVito2012}, and
polarization sets are from Refs.~\cite{Roberts1991,Delaroche1983,Floyd1982}. All available angles in the selected training sets are retained, including the forward-angle point in the 14.6-MeV set (15 points). The total is 829
cross-section measurements and 240 analyzing-power measurements, with
repeated measurements retained as separate observations. Polarization
measurements at 5.969, 6.967, 7.962, and 8.958~MeV are associated with
6.0, 7.0, 7.97, and 9.0~MeV, respectively, and the 9.97-MeV anchor
combines 9.95 and 9.97~MeV. These small energy offsets are an approximation.
The remaining anchor is 13.9~MeV. The polarization record 12844007~\cite{Floyd1983} at
9.97 and 13.9~MeV is excluded as a duplicate: its two energy blocks
repeat the same angular values as the independently retained 13.9-MeV
record, 12859002~\cite{Floyd1982}. At 9.97~MeV, subentry 13635002~\cite{Delaroche1983} is retained alongside
13531003~\cite{Roberts1991}.

Following the EXFOR frame convention~\cite{LEXFOR2025}, generic
laboratory-frame ANG/DATA columns are converted to the
center-of-mass frame with the elastic two-body angular transformation
and solid-angle Jacobian, and explicitly labeled ANG-CM/DATA-CM columns
are used directly. This conversion is applied to the 14.6-MeV subentry 12935013~\cite{Hansen1985}, with the corresponding cross-section uncertainties transformed by the same Jacobian.

A few further records required a choice. At 20~MeV, 12865002~\cite{Finlay1984} is used
in place of 10871002~\cite{Rapaport1978} after a shape comparison that also consulted
KD2003, and a sensitivity fit includes both rather than treating either
as established. Subentry 40288004~\cite{Belovitskii1972} at 13.7~MeV carries a $\pm10^\circ$
angular resolution, a 150-keV energy half-width, and a 10\%
incident-flux uncertainty, and is included in the sensitivity fit with
an explicit uniform $\pm10^\circ$ angular-acceptance average. Subentry
12701005 at 30.3 and 40~MeV duplicates 14317002 and 14317003~\cite{DeVito2012} to within
rounding (maximum difference 0.02~mb/sr) and is omitted to avoid double
counting, and the unverified 7.75-MeV pair 22121035/22121036 (nominally Ref.~\cite{Schreder1989}, whose STATUS field attributes this particular table to an unpublished thesis rather than the journal article itself) is
excluded for unresolved reference attribution. These selections and the underlying EXFOR records are archived.

The objective does not use individual experimental errors. A posteriori
we report
\begin{align}
 \chi^2_\sigma=\sum_{n:\delta\sigma_n>0}
 \left(\frac{\sigma_n^{\rm calc}-\sigma_n^{\rm exp}}{\delta\sigma_n}\right)^2,
 \\
 \chi^2_{Ay}=\sum_{n:\delta A_{y,n}>0}
 \left(\frac{A_{y,n}^{\rm calc}-A_{y,n}^{\rm exp}}{\delta A_{y,n}}\right)^2.
\end{align}
Unlike the training residuals $L_{{\rm CS},i}$ and $L_{Ay,i}$ defined
above, which are unweighted RMS values entering the optimization, these
$\chi^2$ sums weight each point by its own reported experimental
uncertainty and are computed only after training, for reporting.
Coverage by reported errors is stated explicitly, and absent errors are
not replaced by assumed values. These diagnostics use diagonal errors and
are not reduced $\chi^2$ values: the effective degrees of freedom are
unknown and normalization correlations are not fitted. In particular,
the 3\% cross-section normalization uncertainty stated for Roberts'
13531002~\cite{Roberts1991} is separate from its pointwise errors. For the asymmetric percentage errors of 10412017~\cite{Kinney1974}, the reported
upper or lower uncertainty is selected according to the sign of the
calculated-minus-measured residual.


\section{Results}
\label{sec:results}

\begin{figure}[htb]
\centering
\includegraphics[width=0.9\columnwidth]{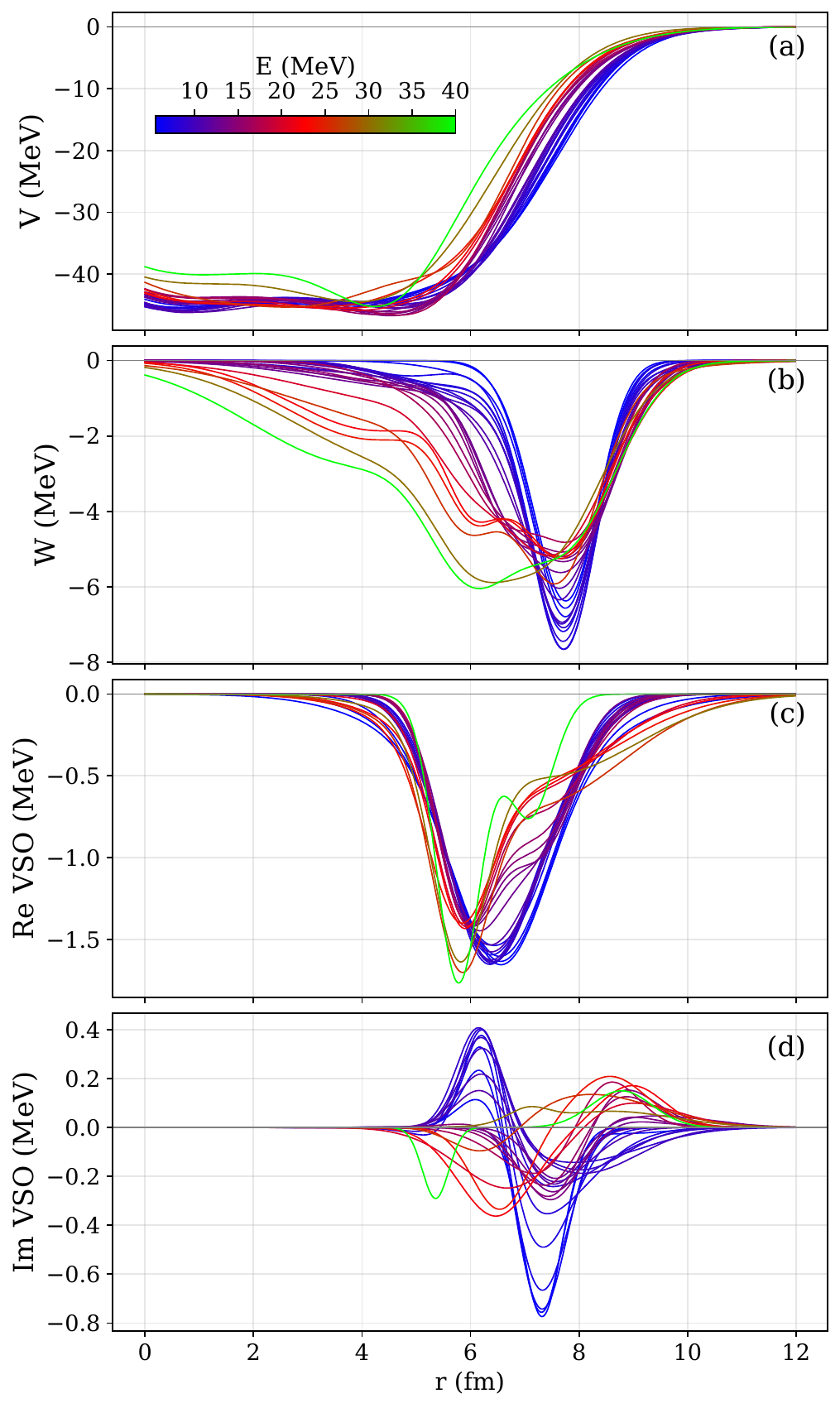}
\caption{Reconstructed optical-potential components at the 24 incident energies: (a) real central, (b) imaginary central, (c) real spin-orbit, and (d) imaginary spin-orbit. The color scale indicates the laboratory energy.}
\label{fig:potential_terms}
\end{figure}

Figure~\ref{fig:potential_terms} shows the reconstructed
optical potentials for the 24 incident energies considered
in this work. Despite the absence of a prescribed
Woods--Saxon geometry, the resulting potentials exhibit
several features commonly associated with phenomenological
optical models. The real central component displays a
predominantly volume-like structure, whereas the imaginary
component exhibits a pronounced surface contribution whose
radial distribution evolves with the incident energy.
The real spin-orbit interaction remains localized around
the nuclear surface, while its imaginary counterpart
displays a more diverse radial behavior.

\begin{figure*}[thb]
\centering
\includegraphics[width=\textwidth]{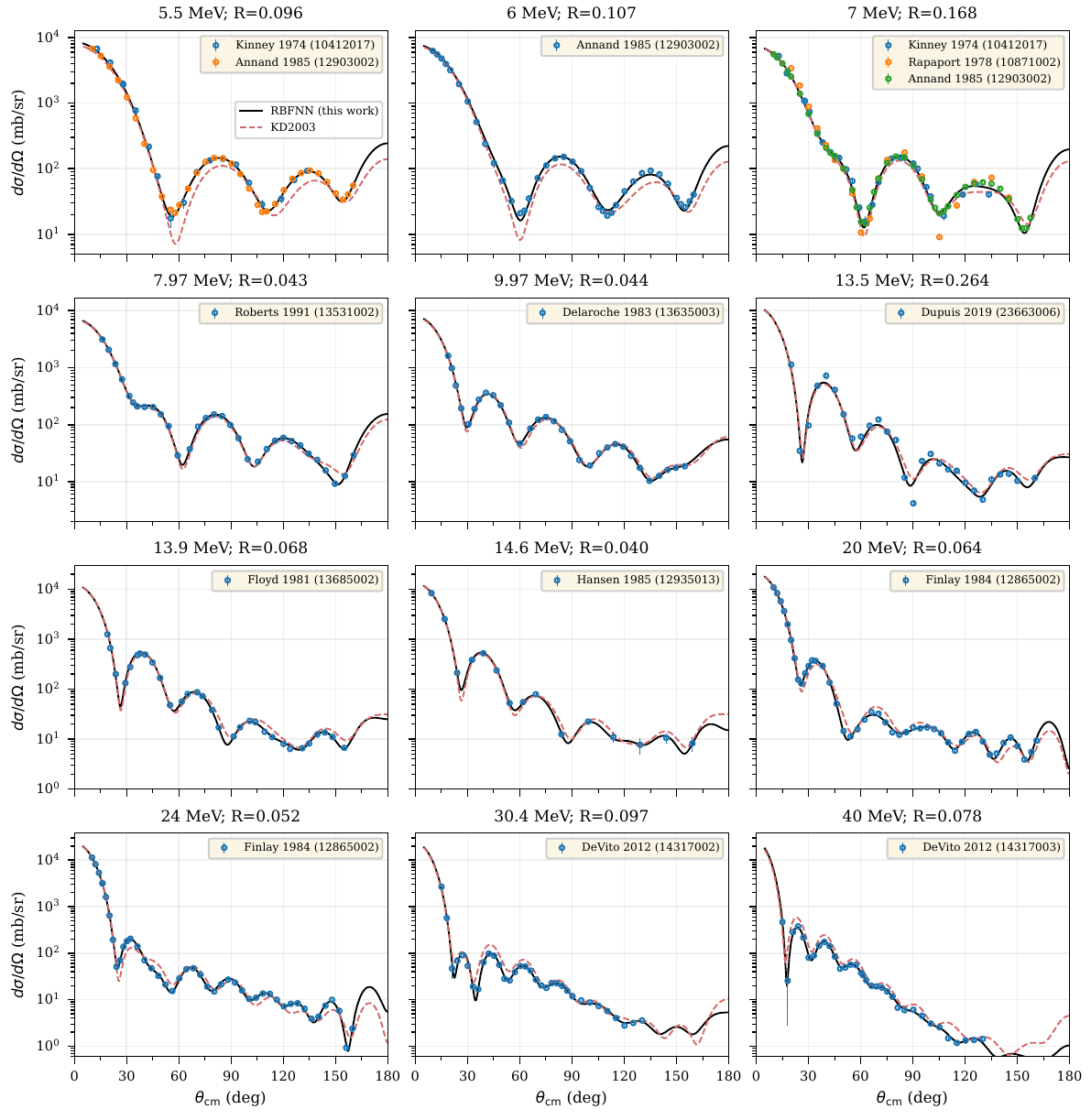}
\caption{Absolute differential cross sections at 12 representative energies, with results at all 24 energies available from the author upon request. Solid: RBFNN (this work). Dashed: KD2003~\cite{Koning2003} with the stated spin-orbit convention. Symbols and error bars: data from Refs.~\cite{Kinney1974,Annand1985,Rapaport1978,Roberts1991,Delaroche1983,Dupuis2019,Floyd1981,Hansen1985,Finlay1984,DeVito2012}, labeled by author, year, and EXFOR subentry. Panel errors are pooled logarithmic RMSE. All supplied training angles are retained.}
\label{fig:cs_all}
\end{figure*}

\begin{figure*}[t]
\centering
\includegraphics[width=\textwidth]{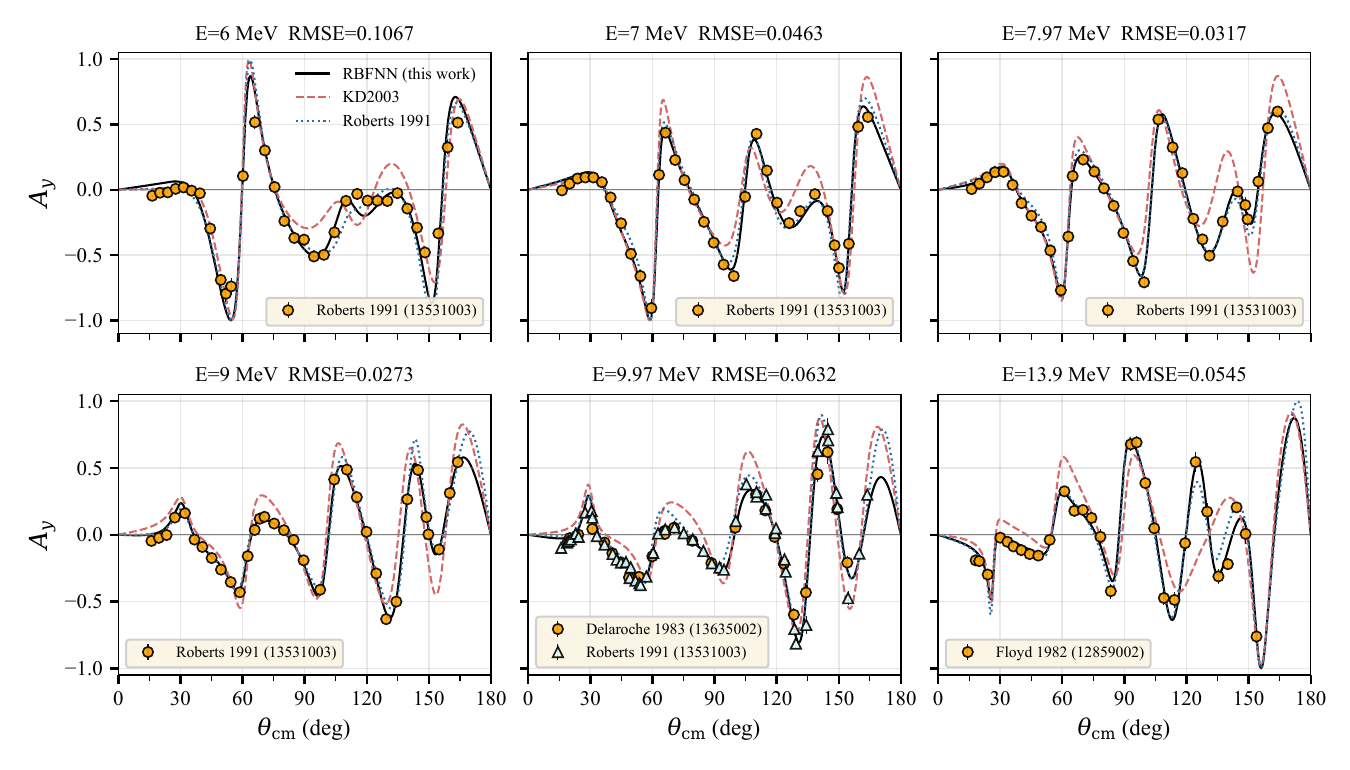}
\caption{Analyzing powers for RBFNN (this work), KD2003~\cite{Koning2003}, and the nuclear part of the Roberts potential~\cite{Roberts1991}. Data are from Refs.~\cite{Roberts1991,Delaroche1983,Floyd1982}, and author, year, and EXFOR subentry identify the measurements in each panel. All errors shown are the tabulated pointwise errors.}
\label{fig:ay}
\end{figure*}

\begin{figure}[bt]
\centering
\includegraphics[width=\columnwidth]{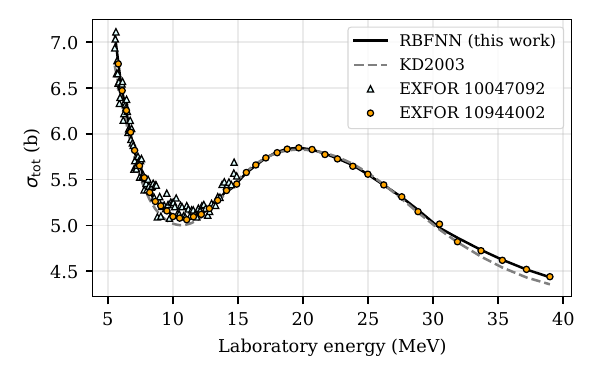}
\caption{Total cross sections for the RBFNN fit and KD2003~\cite{Koning2003}. The 40 points entering the joint training are orange circles (EXFOR 10944002, 99\%-enriched $^{208}$Pb, Shamu~\textit{et al.}~\cite{Shamu1980}). Cyan triangles (subentry 10047092, 70.2\% $^{208}$Pb, Foster and Glasgow~\cite{Foster1971}) are a contextual comparison, excluded from training.}
\label{fig:integrated}
\end{figure}

The scattering observables
obtained from the reconstructed potentials are presented
in Figs.~\ref{fig:cs_all}, \ref{fig:ay}, and
\ref{fig:integrated}, corresponding to differential cross
sections, analyzing powers, and total cross sections,
respectively. In the following analysis, we quantify the
agreement with the experimental data, investigate the
individual contributions of energy regularization and
polarization measurements, and discuss the physical
properties of the reconstructed potentials in comparison
with established phenomenological parametrizations.

Table~\ref{tab:ablation} summarizes the matched controls. Even in the absence of polarization data, coupling neighboring energies improves the description of the analyzing power. The comparison between models A and C reveals a reduction of approximately 29\% in the mean analyzing-power RMSE, suggesting that energy regularization can favor potential configurations with improved descriptions of observables not explicitly included in the optimization. This improvement comes at the expense of a larger differential cross-section residual, illustrating the trade-off introduced by energy regularization.
\begin{table}[t]
\caption{Matched 1000-epoch controls. Cross-section errors are pooled logarithmic RMSE, averaged over 24 energies, and polarization errors are averaged over the six anchors and include predictions when polarization was omitted. $N_{\rm em}$ counts energies with a physical channel $|S|>1+10^{-6}$.}
\label{tab:ablation}
\begin{ruledtabular}
\begin{tabular}{lrrr}
Model & $\langle R_\sigma\rangle$ & $\langle R_{Ay}\rangle$ & $N_{\rm em}$ \\
\hline
A & 0.0936 & 0.5263 & 5 \\
B & 0.1029 & 0.0470 & 6 \\
C & 0.1254 & 0.3755 & 1 \\
D & 0.1379 & 0.0747 & 2 \\
\end{tabular}
\end{ruledtabular}
\end{table}
Including polarization data substantially improves the analyzing-power fit in both the uncoupled (A versus B) and coupled (C versus D) calculations. Within the fixed optimization budget, energy coupling increases the training residuals in both the differential cross sections and analyzing powers when both observables are fitted (B versus D). The benefit of coupling must therefore be assessed using withheld data as well as training errors.
\begin{table*}[t]
\caption{Constrained RBFNN fit and KD2003. $R_\sigma$ is the pooled logarithmic RMSE. Volume integrals are in MeV fm$^3$. Counts include all training angles. A dash indicates no polarization data at that energy. The EXFOR column gives the differential-cross-section subentry(ies) at each energy, each preceded by its reference.}
\label{tab:rmse}
\begin{ruledtabular}
\begin{tabular}{rrrlrrrrr}
$E$ (MeV) & $N_\sigma$ & $N_{Ay}$ & EXFOR & $R_\sigma^{\mathrm{RBFNN}}$ & $R_\sigma^{KD}$ & $R_{Ay}^{\mathrm{RBFNN}}$ & $J_V/A$ & $J_W/A$ \\
\hline
5.5 & 52 & -- & \cite{Kinney1974}10412017, \cite{Annand1985}12903002 & 0.096 & 0.405 & -- & -408.2 & -35.2 \\
6 & 38 & 33 & \cite{Annand1985}12903002 & 0.107 & 0.323 & 0.107 & -399.5 & -35.5 \\
6.5 & 40 & -- & \cite{Annand1985}12903002 & 0.053 & 0.233 & -- & -397.3 & -39.7 \\
7 & 86 & 33 & \cite{Kinney1974}10412017, \cite{Rapaport1978}10871002, \cite{Annand1985}12903002 & 0.168 & 0.226 & 0.046 & -396.6 & -41.8 \\
7.5 & 29 & -- & \cite{Dupuis2019}23663006 & 0.166 & 0.282 & -- & -390.0 & -48.4 \\
7.97 & 32 & 33 & \cite{Roberts1991}13531002 & 0.043 & 0.149 & 0.032 & -390.7 & -45.2 \\
8.5 & 21 & -- & \cite{Kinney1974}10412017 & 0.094 & 0.152 & -- & -393.9 & -46.0 \\
9 & 23 & 34 & \cite{Rapaport1978}10871002 & 0.054 & 0.134 & 0.027 & -387.7 & -46.3 \\
9.5 & 29 & -- & \cite{Dupuis2019}23663006 & 0.104 & 0.147 & -- & -385.2 & -46.9 \\
9.97 & 31 & 77 & \cite{Delaroche1983}13635003 & 0.044 & 0.114 & 0.063 & -384.3 & -47.7 \\
11 & 25 & -- & \cite{Rapaport1978}10871002 & 0.058 & 0.171 & -- & -378.7 & -47.6 \\
11.5 & 29 & -- & \cite{Dupuis2019}23663006 & 0.151 & 0.216 & -- & -375.5 & -47.0 \\
13 & 30 & -- & \cite{Dupuis2019}23663006 & 0.105 & 0.291 & -- & -359.4 & -53.1 \\
13.5 & 28 & -- & \cite{Dupuis2019}23663006 & 0.264 & 0.332 & -- & -360.3 & -50.6 \\
13.9 & 31 & 30 & \cite{Floyd1981}13685002 & 0.068 & 0.189 & 0.055 & -358.6 & -51.1 \\
14.6 & 15 & -- & \cite{Hansen1985}12935013 & 0.040 & 0.169 & -- & -351.0 & -49.2 \\
15.5 & 30 & -- & \cite{Dupuis2019}23663006 & 0.177 & 0.267 & -- & -344.8 & -52.3 \\
16.9 & 29 & -- & \cite{Floyd1981}13685002 & 0.095 & 0.305 & -- & -349.0 & -47.7 \\
20 & 45 & -- & \cite{Finlay1984}12865002 & 0.064 & 0.264 & -- & -335.4 & -54.3 \\
22 & 44 & -- & \cite{Finlay1984}12865002 & 0.051 & 0.316 & -- & -330.5 & -58.2 \\
24 & 45 & -- & \cite{Finlay1984}12865002 & 0.052 & 0.329 & -- & -325.4 & -56.7 \\
26 & 29 & -- & \cite{Rapaport1978}10871002 & 0.104 & 0.339 & -- & -314.4 & -59.0 \\
30.4 & 34 & -- & \cite{DeVito2012}14317002 & 0.097 & 0.345 & -- & -289.8 & -64.7 \\
40 & 34 & -- & \cite{DeVito2012}14317003 & 0.078 & 0.442 & -- & -281.9 & -69.7 \\
\end{tabular}
\end{ruledtabular}
\end{table*}
\begin{table*}[t]
\caption{Analyzing-power comparisons at identical tabulated angles. Roberts denotes the nuclear potential from Table I of Ref.~\cite{Roberts1991}, without its compound-elastic or Mott--Schwinger corrections. The last column gives the percentage reduction in RMSE relative to Roberts, not statistical significance.}
\label{tab:ay}
\begin{ruledtabular}
\begin{tabular}{rrlrrrrr}
$E$ (MeV) & $N_{Ay}$ & EXFOR & $R_{Ay}^{\mathrm{RBFNN}}$ & $R_{Ay}^{C}$ & Roberts & KD2003 & Reduction (\%) \\
\hline
6 & 33 & \cite{Roberts1991}13531003 & 0.1067 & 0.3248 & 0.1216 & 0.1506 & 12.3 \\
7 & 33 & \cite{Roberts1991}13531003 & 0.0463 & 0.2805 & 0.0792 & 0.1443 & 41.6 \\
7.97 & 33 & \cite{Roberts1991}13531003 & 0.0317 & 0.3678 & 0.0587 & 0.1824 & 45.9 \\
9 & 34 & \cite{Roberts1991}13531003 & 0.0273 & 0.4067 & 0.0510 & 0.1471 & 46.4 \\
9.97 & 77 & \cite{Roberts1991}13531003,\cite{Delaroche1983}13635002 & 0.0632 & 0.3290 & 0.0891 & 0.1583 & 29.1 \\
13.9 & 30 & \cite{Floyd1982}12859002 & 0.0545 & 0.5444 & 0.0830 & 0.2349 & 34.3 \\
\end{tabular}
\end{ruledtabular}
\end{table*}
For the final constrained fit, Table~\ref{tab:rmse} gives the differential cross-section errors at all 24 energies. The RBFNN reproduces the differential cross-section data more closely than KD2003 at all 24 fitted energies. The mean logarithmic RMSE decreases from 0.2558 to 0.0972, corresponding to a reduction of approximately 62\%. The mean analyzing-power RMSE is 0.0550. Its diagonal-error diagnostics, $\chi_\sigma^2/N_{\rm err}=5.25$ for 829 points with available errors and $\chi_{Ay}^2/N_{Ay}=7.13$ for 240 polarization points, are not reduced $\chi^2$ statistics. The same diagnostics for KD2003, using identical experimental data and the same uncertainty prescription, are $\chi_\sigma^2/N_{\rm err}=35.9$ and $\chi_{Ay}^2/N_{Ay}=38.3$.
The maximum $|S_{lj}|$ at the fitted energy nodes is 1.00000009, within the adopted contractivity tolerance. The criterion is also satisfied at the total-cross-section measurement energies.
In the matched D control, the imaginary spin-orbit profile has both signs above a $10^{-3}$-MeV magnitude threshold within 12~fm at 10 of the 24 energies. At the six polarization anchors, the mean radial RMS differences between D and C are 0.222~MeV for the real spin-orbit component and 0.186~MeV for its imaginary component. These differences quantify the sensitivity of the reconstructed spin-orbit components to the inclusion of polarization data; they do not independently establish the sign-changing radial structures.


\begin{table}[t]\caption{Total-cross-section errors for the curves in Fig.~\ref{fig:integrated}, evaluated on the 40 digitized points from the 99\%-enriched sample (EXFOR 10944002)~\cite{Shamu1980}. These total data enter the RBF objective, and the RBFNN fit uses explicit potential interpolation at each actual measurement energy. The RMSE is in barns and differs from the logarithmic differential-cross-section metric in Table~\ref{tab:rmse}. MARE denotes the mean absolute relative error. }\label{tab:total}
\begin{ruledtabular}
\begin{tabular}{lrr}
Model & RMSE (b) & MARE (\%) \\
\hline
RBFNN (this work) & 0.0143 & 0.20 \\
KD2003 & 0.0736 & 1.02 \\
\end{tabular}
\end{ruledtabular}
\end{table}
As shown in Fig.~\ref{fig:integrated} and Table~\ref{tab:total}, the total-cross-section RMSE for the enriched target is 0.0143~b for the RBFNN fit and 0.0736~b for KD2003. These measurements are included in the joint optimization and therefore assess training agreement.
\begin{figure}[htb]
\centering
\includegraphics[width=\columnwidth]{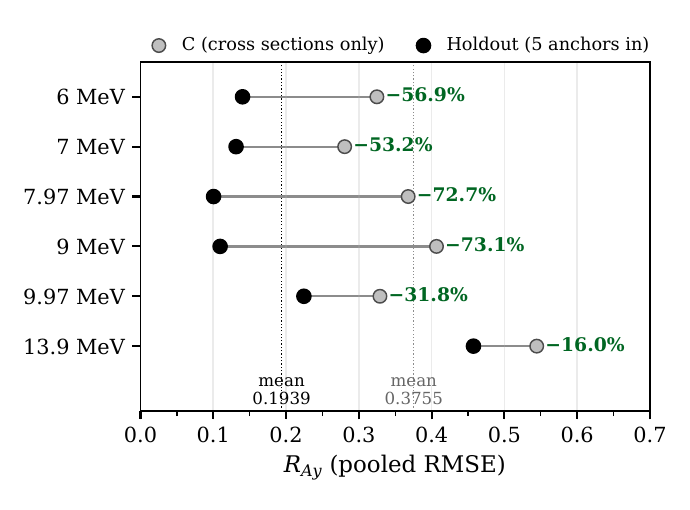}
\caption{Analyzing-power prediction errors obtained by withholding polarization data at one energy while retaining its differential cross sections and polarization data at the remaining five energies. Model C is trained without polarization data. Percentages indicate the relative change in RMSE with respect to model C; vertical dotted lines denote the mean errors.}
\label{fig:holdout}
\end{figure}

Figure~\ref{fig:holdout} shows that incorporating polarization measurements at the remaining five energies improves the analyzing-power predictions at all six tested energies, with RMSE reductions ranging from 16.0\% to 73.1\%. The mean RMSE decreases from 0.3755 to 0.1939, a reduction of approximately 48.4\%.

The largest improvements occur at 7.97 and 9~MeV, whereas the smallest occurs at 13.9~MeV, the most isolated energy among the available polarization data sets. This suggests that proximity in energy may influence the effectiveness of the coupling, though six holdout cases remain an exploratory basis for this relation. These tests retain the differential cross sections at the withheld polarization energy and use the matched-control objective rather than the final three-observable fit.

The same six holdout values can be compared with KD2003's analyzing-power RMSE already listed in Table~\ref{tab:ay}. The RBFNN holdout is lower at four of the six energies (6, 7, 7.97, and 9~MeV); KD2003 is lower at the two highest polarization energies, 9.97 and 13.9~MeV (0.1583 and 0.2349, against 0.2245 and 0.4575), giving KD2003 a lower mean over these six energies (0.1696 against 0.1939). Unlike the matched-control comparisons, this is a fixed global parametrization evaluated against a model trained without that energy's polarization data.

\subsection{Comparison with published potentials}
KD2003 is a global systematic parametrization rather than a local refit
to these selected data, and we evaluate its published coefficients
directly, without refitting them.
Its spin-orbit term is written with $\bm l\cdot\boldsymbol\sigma$, and
since $\boldsymbol\sigma=2\bm S$, using the operator in Eq.~\eqref{eq:U}
requires a factor of two in its coefficient. The same conversion is
required for Eq.~(8) of Roberts~\textit{et al.}~\cite{Roberts1991}.
All comparisons use the same masses, kinematics, and observable convention.
The separate independent-solver check tests both the KD coefficients
and their propagation to observables.

Roberts~\textit{et al.} measured the five 6--10-MeV polarization sets,
and the combined 9.97-MeV anchor also contains earlier data, while the
13.9-MeV data are from another experiment. Their conventional analysis used differential cross sections, analyzing powers, and total cross sections, with an additional weight on polarization [Eq.~(9) and Sec.~IV of Ref.~\cite{Roberts1991}].
Their calculation also included the Mott--Schwinger interaction and
compound-elastic corrections at 6 and 7~MeV. Our local nuclear
potential calculation does not reproduce these corrections. The
recomputed Roberts columns therefore compare the nuclear-potential
predictions under our solver convention, not a reproduction of the
authors' complete published fit. As shown in Table~\ref{tab:ay}, the final RBFNN fit yields smaller analyzing-power RMSE values than both KD2003 and the nuclear part of the Roberts potential at all six energies. These are comparisons with fitted data and published potentials, rather than a matched comparison of radial representations.

\subsection{Volume integrals and flux loss}
For the real and imaginary central terms we define
\begin{equation}
 J_f/A=\frac{4\pi}{A}\int_0^\infty f(r)r^2\,dr,
 \qquad f=V,W,
 \label{eq:J}
\end{equation}
where $A=208$ is the target mass number.
The volume integrals are expressed in MeV~fm$^3$. These integrals characterize the radial strength of the central interaction, whereas the reaction and total cross sections follow from the partial-wave $S$ matrix:
\begin{align}
 \sigma_R&=\frac\pi{k^2}\sum_l\{(l+1)(1-|S_l^+|^2)
                            +l(1-|S_l^-|^2)\},\\
 \sigma_{\rm tot}&=\frac{2\pi}{k^2}\sum_l\{(l+1)(1-\operatorname{Re}S_l^+)
                            +l(1-\operatorname{Re}S_l^-)\}.
\end{align}
The elastic partial-wave sum supplies the check
$\sigma_{\rm tot}=\sigma_{\rm el}+\sigma_R$. This identity can hold even
when a channel is emissive, so it does not replace the contractivity test.

\begin{figure}[htb]
\centering
\includegraphics[width=\columnwidth]{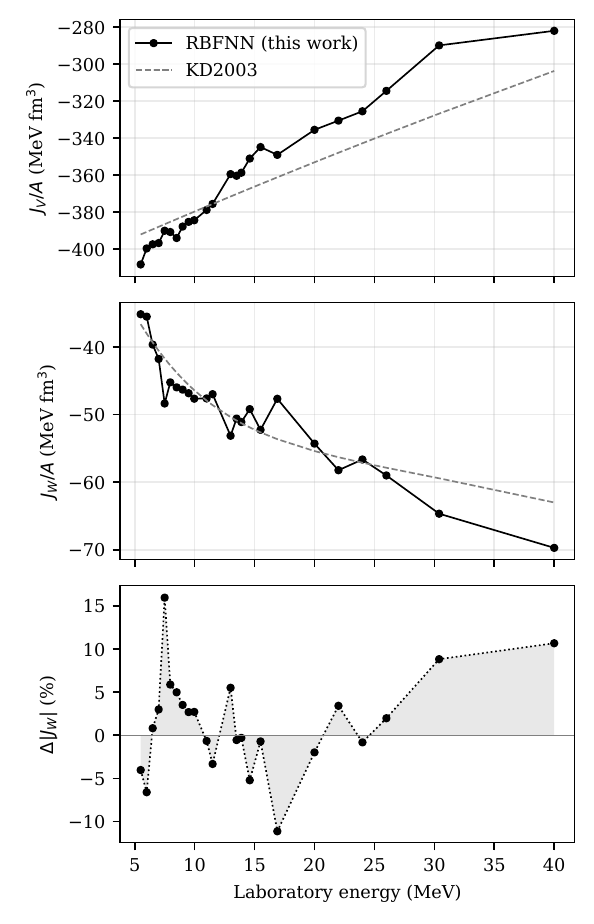}
\caption{Central volume integrals for RBFNN (this work) and KD2003~\cite{Koning2003}. The third panel shows the relative difference $100(|J_W^{\rm RBFNN}|/|J_W^{\rm KD2003}|-1)$ in percent, with shading between zero and the curve. A difference in this radial moment is not an equal fractional difference in reaction cross section.}
\label{fig:volume_integrals}
\end{figure}

Figure~\ref{fig:volume_integrals} shows that the real
volume integral generally becomes less negative with
increasing energy, while the magnitude of the imaginary
volume integral increases. The reconstructed real
integral departs from KD2003 at the upper end of the
energy range, where the magnitude of the imaginary
integral also exceeds that of the global reference.
At 40~MeV, the magnitude of the imaginary volume integral is 10.7\% larger than KD2003, whereas the change in the reaction cross section is 3.2\%. This illustrates that the radial moment of the imaginary central interaction and the attenuation of the elastic partial waves carry distinct information about the potential and scattering dynamics.

The energy regularization is weaker at the upper endpoint than across closely spaced interior nodes: the 30.4--40-MeV interval has a weight of 0.1042~MeV$^{-1}$, compared with 2.5~MeV$^{-1}$ for the 13.5--13.9-MeV interval. The endpoint also has only one neighbor. The difference in $|J_W|$ at 40~MeV should therefore be interpreted in light of this regularization and does not by itself establish stronger physical absorption.

Although $W$ is nonpositive, the imaginary spin-orbit interaction can produce emissive regions in $W+l\operatorname{Im}V_{\rm SO}/2$ or $W-(l+1)\operatorname{Im}V_{\rm SO}/2$. This motivates the explicit elastic-channel contractivity test described above.

\section{Conclusions}
\label{sec:conclusions}

In this work, we have investigated the reconstruction of
neutron optical potentials directly from experimental
scattering observables using radial basis function neural
networks. For the $n+{}^{208}$Pb system, differential and
total cross sections and analyzing powers were incorporated
into a joint optimization over 24 incident energies between
5.5 and 40~MeV, without imposing the conventional
Woods--Saxon radial geometry.

The reconstructed potentials recover several features
familiar from phenomenological optical models, including
a predominantly volume-like real central interaction
and a surface-localized real spin-orbit component.
The resulting scattering observables show improved
agreement with experimental data relative to the
Koning--Delaroche global parametrization, while
elastic-channel contractivity is satisfied within
the adopted numerical tolerance in the final fit.

The controlled calculations demonstrate the importance
of combining complementary experimental information.
The distinct sensitivities of differential cross sections
and polarization observables, as well as the benefits
of incorporating measurements at nearby energies,
have been investigated in previous
studies~\cite{CatacoraRios2021,CatacoraRios2019}.
Within the present framework, energy regularization
alone reduces the analyzing-power prediction error
by approximately 29\%, while incorporating polarization
measurements at other energies further reduces the
mean withheld analyzing-power RMSE by approximately
48\% relative to the regularized cross-section-only
reference. These results highlight the usefulness of
exploiting complementary observables and their energy
dependence in optical-potential reconstruction.

Although the inverse problem remains nonunique and
the detailed radial structures require further
uncertainty analysis, the present approach provides
a flexible framework for integrating diverse experimental
scattering observables into a common optimization
procedure.

Looking ahead, our aim is to extend this framework
across a broader range of target nuclei, incident energies,
and reaction observables, taking advantage of the extensive
experimental databases accumulated over decades and the
computational capabilities of modern gradient-based
optimization methods. Such developments may contribute
to the construction of more comprehensive data-driven
nuclear optical potentials.

\section*{Data and code availability}
Data, code, and trained parameters are available from the author upon request.

\bibliographystyle{apsrev4-2}
\bibliography{refs}

@book{Tikhonov1977,
  author    = {Tikhonov, A. N. and Arsenin, V. Y.},
  editor    = {John, Fritz},
  title     = {Solutions of Ill-Posed Problems},
  publisher = {Winston},
  address   = {Washington, D.C.},
  year      = {1977},
  note      = {distributed solely by Halsted Press, New York; translated from the Russian \textit{Metody resheniya nekorrektnykh zadach}},
  isbn      = {0-470-99124-0}
}

@article{Koning2003,
  author  = {Koning, A. J. and Delaroche, J. P.},
  title   = {Local and global nucleon optical models from 1~keV to 200~MeV},
  journal = {Nucl. Phys. A},
  volume  = {713},
  pages   = {231},
  year    = {2003},
  doi     = {10.1016/S0375-9474(02)01321-0}
}

@article{Roberts1991,
  author  = {Roberts, M. L. and Felsher, P. D. and Weisel, G. J. and Chen, Zemin
             and Howell, C. R. and Tornow, W. and Walter, R. L. and Horen, D. J.},
  title   = {Measurement of $A_y(\theta)$ for $n+{}^{208}$Pb from 6 to 10~MeV
             and the neutron-nucleus interaction over the energy range from bound states at $-17$~MeV up to scattering at 40~MeV},
  journal = {Phys. Rev. C},
  volume  = {44},
  pages   = {2006},
  year    = {1991},
  doi     = {10.1103/PhysRevC.44.2006}
}

@article{Lei2026,
  author  = {Lei, Jin},
  title   = {Bidirectional Neural Networks for Global Nucleon-Nucleus Optical
             Model Calculations},
  journal = {Phys. Rev. C},
  volume  = {114},
  pages   = {014620},
  year    = {2026},
  doi     = {10.1103/qw54-df4l},
  eprint  = {2512.22500},
  archivePrefix = {arXiv}
}

@phdthesis{Daningburg2026,
  author = {Daningburg, Karl},
  title  = {Improving Neutron Scattering and Fission Modeling with Modern
            Machine Learning},
  school = {Rochester Institute of Technology},
  year   = {2026},
  month  = {7},
  note   = {\url{https://repository.rit.edu/theses/12708/}}
}

@unpublished{DaningburgFisher2026,
  author  = {Daningburg, Karl and Lovell, A. E. and Mohan, Arvind T.
             and O'Shaughnessy, R.},
  title   = {Rapid Uncertainty Quantification on a Latent Field using
             Fisher Information},
  year    = {2026},
  eprint  = {2609.29969},
  archivePrefix = {arXiv},
  url     = {https://arxiv.org/abs/2609.29969},
  note    = {{LA-UR}-26-28459}
}

@article{CatacoraRios2019,
  author  = {Catacora-Rios, M. and King, G. B. and Lovell, A. E.
             and Nunes, F. M.},
  title   = {Exploring experimental conditions to reduce uncertainties
             in the optical potential},
  journal = {Phys. Rev. C},
  volume  = {100},
  pages   = {064615},
  year    = {2019},
  doi     = {10.1103/PhysRevC.100.064615},
  eprint  = {2112.00873},
  archivePrefix = {arXiv}
}

@article{CatacoraRios2021,
  author  = {Catacora-Rios, M. and King, G. B. and Lovell, A. E.
             and Nunes, F. M.},
  title   = {Statistical tools for a better optical model},
  journal = {Phys. Rev. C},
  volume  = {104},
  pages   = {064611},
  year    = {2021},
  doi     = {10.1103/PhysRevC.104.064611},
  eprint  = {2012.06653},
  archivePrefix = {arXiv}
}

@article{DispersiveOM2024,
  author  = {Atkinson, M. C. and Dickhoff, W. H.},
  title   = {Neutron skins: A perspective from dispersive optical
             models},
  journal = {Front. Phys.},
  volume  = {12},
  pages   = {1487314},
  year    = {2024},
  doi     = {10.3389/fphy.2024.1487314},
  eprint  = {2408.16097},
  archivePrefix = {arXiv}
}

@article{PINNInverse2026,
  author  = {Awasthi, Ayushi and Kant, Ishwar and Sharma, Arushi
             and Kumar, M. R. Ganesh and Sastri, O. S. K. S.},
  title   = {Constructing inverse potentials from scattering phase
             shifts using a physics-informed neural-network framework:
             Application to neutron-alpha scattering},
  journal = {Nucl. Phys. A},
  volume  = {1077},
  pages   = {123528},
  year    = {2027},
  doi     = {10.1016/j.nuclphysa.2026.123528},
  eprint  = {2605.02264},
  archivePrefix = {arXiv}
}

@article{Balassa2023,
  author  = {Balassa, G{\'a}bor},
  title   = {Fixed-energy inverse scattering with radial basis function
             neural networks and its application to neutron-alpha
             interactions},
  journal = {Prog. Theor. Exp. Phys.},
  volume  = {2023},
  pages   = {113A01},
  year    = {2023},
  doi     = {10.1093/ptep/ptad131}
}

@techreport{Kinney1974,
  author      = {Kinney, W. E. and Perey, F. G.},
  title       = {$^{206}$Pb, $^{207}$Pb and $^{208}$Pb neutron elastic and
                 inelastic scattering cross sections from 5.50 to 8.50~MeV},
  institution = {Oak Ridge National Laboratory},
  number      = {ORNL-4909},
  year        = {1974}
}

@article{Rapaport1978,
  author  = {Rapaport, J. and Cheema, T. S. and Bainum, D. E. and Finlay, R. W.
             and Carlson, J. D.},
  title   = {Neutron scattering from Pb-208},
  journal = {Nucl. Phys. A},
  volume  = {296},
  pages   = {95},
  year    = {1978},
  doi     = {10.1016/0375-9474(78)90414-1}
}

@article{Finlay1984,
  author  = {Finlay, R. W. and Annand, J. R. M. and Cheema, T. S. and
             Rapaport, J. and Dietrich, F. S.},
  title   = {Energy dependence of neutron scattering from {$^{208}$Pb} in
             the energy range 7--50~MeV},
  journal = {Phys. Rev. C},
  volume  = {30},
  pages   = {796},
  year    = {1984},
  doi     = {10.1103/PhysRevC.30.796}
}

@article{Annand1985,
  author  = {Annand, J. R. M. and Finlay, R. W. and Dietrich, F. S.},
  title   = {A low-energy optical-model analysis of {$^{208}$Pb} and
             {$^{209}$Bi}},
  journal = {Nucl. Phys. A},
  volume  = {443},
  pages   = {249},
  year    = {1985},
  doi     = {10.1016/0375-9474(85)90263-5}
}

@article{Hansen1985,
  author  = {Hansen, L. F. and Dietrich, F. S. and Pohl, B. A. and Poppe, C. H.
             and Wong, C.},
  title   = {Energy dependence of the optical potential for $n+{}^{208}$Pb
             from 4 to 20~MeV},
  journal = {Phys. Rev. C},
  volume  = {31},
  pages   = {111},
  year    = {1985},
  doi     = {10.1103/PhysRevC.31.111}
}

@article{Delaroche1983,
  author  = {Delaroche, J. P. and Floyd, C. E. and Guss, P. P. and Boyd, R. C.
             and Murphy, K. and Tungate, G. and Walter, R. L.},
  title   = {Complex spin-orbit potential for $^{208}$Pb(n,n)$^{208}$Pb at
             10~MeV},
  journal = {Phys. Rev. C},
  volume  = {28},
  pages   = {1410},
  year    = {1983},
  doi     = {10.1103/PhysRevC.28.1410}
}

@phdthesis{Floyd1981,
  author = {Floyd, Jr., C. E.},
  title  = {Scattering of polarized fast neutrons from beryllium-9,
            iron-54, copper-65, and lead-208: the determination of the
            nucleon-nucleus spin-orbit interaction},
  school = {Duke University},
  year   = {1981}
}

@article{Floyd1982,
  author  = {Floyd, C. E. and Guss, P. P. and Murphy, K. and Howell, C. R.
             and Byrd, R. C. and Tungate, G. and Wender, S. A. and
             Walter, R. L.},
  title   = {Analyzing powers for neutron elastic scattering at forward
             angles},
  journal = {Phys. Rev. C},
  volume  = {25},
  pages   = {1682},
  year    = {1982},
  doi     = {10.1103/PhysRevC.25.1682}
}

@article{DeVito2012,
  author  = {DeVito, R. P. and Khoa, D. T. and Austin, S. M. and Berg, U. E. P.
             and Loc, B. M.},
  title   = {Neutron elastic scattering from {$^{208}$Pb} at 30 and 40~MeV},
  journal = {Phys. Rev. C},
  volume  = {85},
  pages   = {024619},
  year    = {2012},
  doi     = {10.1103/PhysRevC.85.024619}
}

@article{Dupuis2019,
  author  = {Dupuis, M. and Haouat, G. and Delaroche, J.-P. and Bauge, E.
             and Lachkar, J.},
  title   = {Elastic and inelastic neutron scattering on {$^{208}$Pb}},
  journal = {Phys. Rev. C},
  volume  = {100},
  pages   = {044607},
  year    = {2019},
  doi     = {10.1103/PhysRevC.100.044607}
}

@article{Floyd1983,
  author  = {Floyd, C. E. and Guss, P. P. and Byrd, R. C. and Murphy, K.
             and Walter, R. L. and Delaroche, J. P.},
  title   = {Spin-orbit potential properties derived from measurements of
             analyzing powers for neutron scattering from {$^{54}$Fe} and
             {$^{65}$Cu}},
  journal = {Phys. Rev. C},
  volume  = {28},
  pages   = {1498},
  year    = {1983},
  doi     = {10.1103/PhysRevC.28.1498}
}

@article{Belovitskii1972,
  author  = {Belovitskii, G. E. and Kolesnikova, L. N. and Frank, I. M.},
  title   = {Angular distributions of 13.7~MeV neutrons elastically
             scattered by the isotopes {Pb-206, 207, 208}},
  journal = {Sov. J. Nucl. Phys.},
  volume  = {15},
  pages   = {369},
  year    = {1972}
}

@article{Schreder1989,
  author  = {Schreder, G. and Grum, W. and Hammer, J. W. and Hoffmann, K.-W.
             and Schleussner, G. and Dagge, G. and Koch, M. and Bulski, G.
             and Keilbach, G. and Postner, H.},
  title   = {Optical model analysis of polarized neutron scattering from
             yttrium, lanthanum, and thulium},
  journal = {Phys. Rev. C},
  volume  = {39},
  pages   = {1774},
  year    = {1989},
  doi     = {10.1103/PhysRevC.39.1774}
}

@techreport{LEXFOR2025,
  author = {{International Atomic Energy Agency}},
  title = {LEXFOR: Compiler's Manual},
  institution = {IAEA Nuclear Data Section},
  number = {IAEA-NDS-208},
  year = {2025},
  url = {https://www-nds.iaea.org/publications/iaea-nds/iaea-nds-208-202505.pdf}
}

@misc{Shamu1980,
  author = {Shamu, R. E. and Lisowski, P. W. and Moore, M. S. and Morgan, G. L.},
  title = {Neutron Total Cross Sections of {208Pb}, {232Th}, and {238U} from 5 to 150 {MeV}},
  howpublished = {Report LBL-11118, p. 128; EXFOR subentry 10944002},
  year = {1980}
}

@article{Foster1971,
  author = {Foster, Jr., D. G. and Glasgow, D. W.},
  title = {Neutron Total Cross Sections, 2.5--15 {MeV}. {I}. Experimental},
  journal = {Phys. Rev. C},
  volume = {3},
  pages = {576},
  year = {1971},
  doi = {10.1103/PhysRevC.3.576}
}

@misc{SouzaOtoniel2026,
  author        = {Souza, Lucas A. and Otoniel, Edson},
  title         = {Neural Network Potential Reconstruction
                   from Phase Shifts in Resonant
                   {$n+{}^{16}\mathrm{O}$} Scattering},
  year          = {2026},
  eprint        = {2611.32643},
  archivePrefix = {arXiv},
  primaryClass  = {nucl-th}
}
\end{document}